\documentclass[10pt,twocolumn,letterpaper]{article}

\usepackage[pagenumbers]{cvpr} 

\definecolor{cvprblue}{rgb}{0.21,0.49,0.74}
\usepackage[pagebackref,breaklinks,colorlinks,allcolors=cvprblue]{hyperref}
\usepackage{adjustbox}
\usepackage{multirow}
\usepackage{booktabs}
\usepackage{pifont}
\usepackage{makecell}
\usepackage{color}
\usepackage[table,xcdraw]{xcolor}
\usepackage{enumitem}
\usepackage{longtable}
\usepackage{tabularray}
\usepackage{amsmath,amssymb,graphicx,algorithm,algpseudocode}

\def\confName{CVPR}
\def\confYear{2027}

\title{Catch Unauthorized Identity Synthesis Anywhere: Non-Intrusive Watermarking for Traceability of Reference Identity in AI-Generated Portraits}

\author{%
Xincheng Wang\textsuperscript{1}\quad
Jun Jia\textsuperscript{2,*}\quad
Hanchi Sun\textsuperscript{2}\quad
Wei Sun\textsuperscript{3}\quad
Dandan Zhu\textsuperscript{3}\quad\\
Yucheng Zhu\textsuperscript{2}\quad
Zhijun Fang\textsuperscript{4,1}\quad
Guangtao Zhai\textsuperscript{2}\\
{\textsuperscript{1}Donghua University\quad
\textsuperscript{2}Shanghai Jiao Tong University}\\
{\textsuperscript{3}East China Normal University\quad
\textsuperscript{4}Fudan University}\\
\textsuperscript{*}Corresponding author%
}

\begin{document}
\maketitle
\begin{abstract}
The development of customized image generation enhances the controllability and applicability of AIGC, but it also increases security risks, particularly unauthorized identity synthesis threatening portrait rights. To protect portrait rights, embedding-based data-side watermarking for AI-generated images enables reference traceability but inevitably degrades image quality and offers limited reliability. To achieve strong traceability without compromising image quality, this paper proposes a novel two-stage non-intrusive watermarking framework for tracing reference identities used in AI-generated portraits. In the watermark encryption stage, a identity fingerprint extracted from the copyrighted portrait serves as a secret key to encrypt a predefined watermark. In the copyright authentication stage, the same-structure fingerprint derived from the AI-generated portrait is used to decrypt the watermark via error-tolerant identity verification. Critically, unlike existing embedding-based watermarking approaches, the proposed method avoids embedding any information into the original images, thereby achieving lossless visual quality. Experimental results demonstrate that this non-intrusive method can effectively resist diverse configurations of customized generation and exhibits inherent immunity against image purification. In conclusion, this paper resolves the fidelity–detectability trade-off that has long plagued embedding-based approaches, thereby opening a new avenue for reference image traceability in AI-generated content.
\end{abstract}    
\section{Introduction}
\label{sec:intro}
\begin{figure}[!t]
    \centering
    \includegraphics[width=1.0\linewidth]{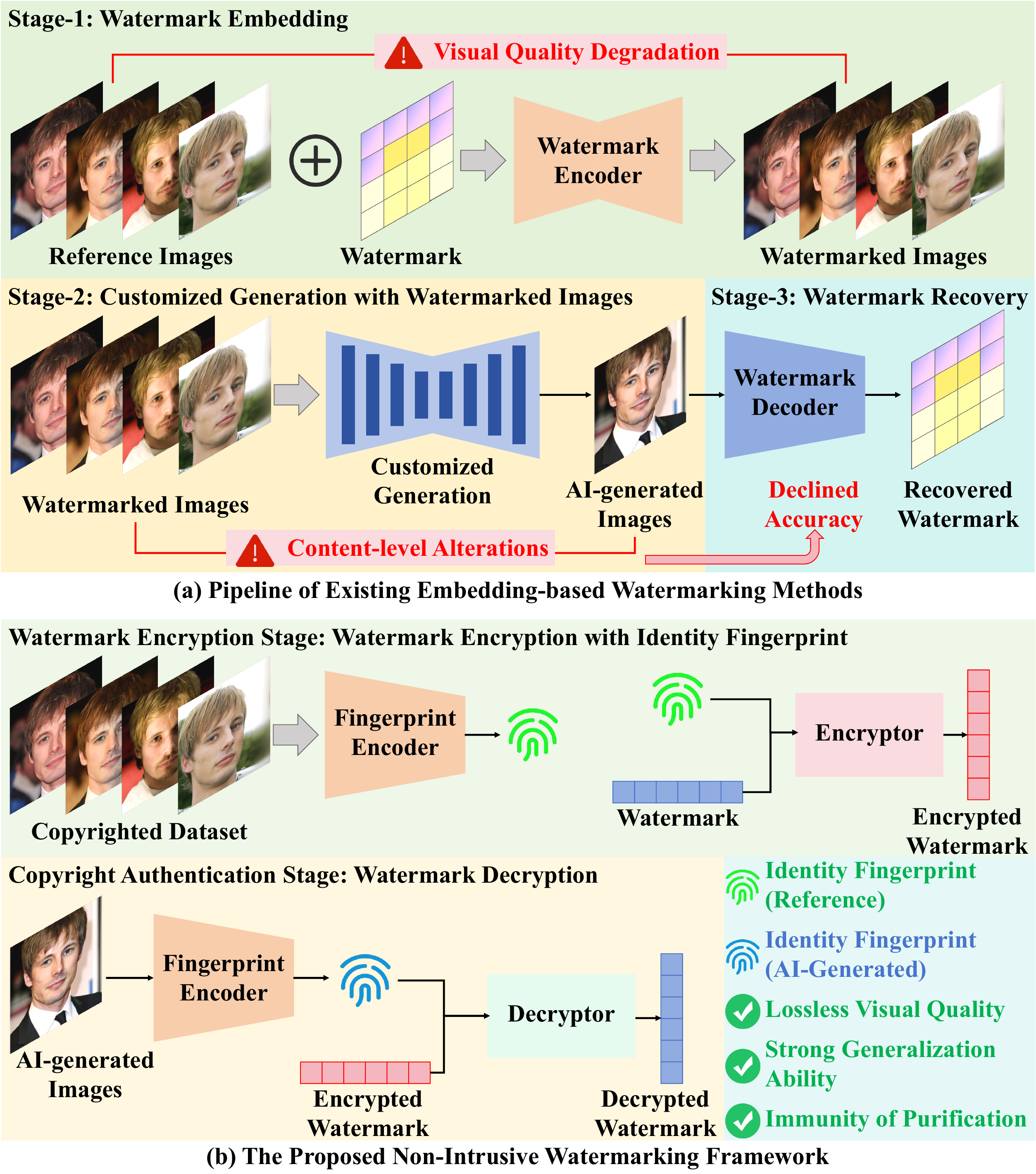}
    \caption{(a) The pipeline of existing embedding-based watermarking methods for traceability of reference images in AI-generated content. (b) The proposed non-intrusive watermarking framework for identity traceability: encode an identity fingerprint for an AI-generated portrait and then use this fingerprint as a secret key to recover a predefined watermark, which is visually lossless for copyrighted portraits.}
    \label{fig:teaser}
\end{figure}

In recent years, denoising diffusion probabilistic models (DDPMs)~\cite{ho2020denoising} have driven a paradigm innovation in image generation, establishing a new state of the art in visual content synthesis through their superior modeling of complex image distributions. With the release of open-source models such as Stable Diffusion, the image generation community has flourished, propelling this task into the era of customized generation: a goal-oriented paradigm that leverages specific image content as references to guide generation. This trend is underpinned by the widespread adoption of efficient fine-tuning methods, such as DreamBooth~\cite{ruiz2023dreambooth} and Low-Rank Adaptation (LoRA)~\cite{hu2022lora}. More recently, zero-shot customized generation, exemplified by IP-Adapter, enables the synthesis of images incorporating target concepts directly from a single reference image, eliminating the need for task-specific fine-tuning. This advancement substantially reduces the resource requirements associated with customized generation, enabling the development of production-ready models.

However, the enhanced controllability and applicability of customized image generation have heightened security risks associated with personal portrait rights. In particular, the unauthorized synthesis of identity-specific portraits may infringe upon the portrait rights of photo owners. Malicious users can generate highly deceptive, identity-targeted content to deliberately undermine an individual’s reputation. To safeguard portrait rights, data-side watermarking techniques have been proposed to reliably trace the provenance of reference identities used in customized portrait generation. Analogous to digital image watermarking, these methods embed imperceptible watermarks into target images for the purpose of copyright verification. Unlike conventional watermarking techniques that prioritize robustness against spatial-domain and frequency-domain attacks, data-side watermarks for AI-generated images must remain detectable even after image generation. This process is illustrated in Figure~\ref{fig:teaser} (a). However, generated results exhibit substantial diversity, stemming from both inter-model and inter-customization-method variability, as well as stochasticity inherent in inference from random initialization. This diversity induces content-level alterations in the carrier images used for watermark detection. As a result, it poses a more challenging problem than conventional watermark detection, where image quality degrades without semantic or structural changes. Consequently, existing embedding-based watermarking methods confront a fundamental trade-off between image fidelity after embedding and watermark detection accuracy.    

To improve the reliability of traceability results without compromising image quality, this paper proposes a novel non-intrusive watermarking framework for tracing the provenance of reference identities in AI-generated portraits. Before presenting the proposed framework, we formalize the objective of customized portrait generation: to generate images that faithfully preserve the facial identity of reference images. Consequently, this process resembles identity-preserving image manipulation that modifies identity-agnostic attributes, such as background, pose, facial expression, and artistic style, while preserving identity-related features. Inspired by image fingerprinting techniques developed for image manipulation detection, we introduce the concept of identity fingerprints into the proposed watermarking framework. Specifically, in customized portrait generation, the identity fingerprint is a compact encoding obtained by disentangling identity-related features from identity-agnostic attributes. 

Based on the above analysis, the proposed non-intrusive watermarking framework comprises two stages as illustrated in Figure~\ref{fig:teaser} (b): the watermark encryption stage and the copyright authentication stage. The watermark encryption stage begins by extracting identity fingerprints for copyrighted portraits. To enable the assignment of unique and diverse identity fingerprints to distinct identities, this paper designs a fingerprint encoder that integrates a pretrained face recognition backbone with a projection network. Copyrighted portraits are initially encoded by the pretrained face recognition model into high-dimensional identity embeddings. Subsequently, these embeddings are projected onto a low-dimensional space and quantized into integer-valued identity fingerprints. The extraction of identity fingerprints enables preliminary reference-image attribution for suspicious AI-generated images. However, identity-fingerprint-based similarity matching alone is insufficient to rigorously verify identity consistency across diverse configurations of customized generation. To address this limitation, our framework introduces a fingerprint-based encryption-decryption pipeline, which is inspired by biometric authentication. The watermark encryption stage employs the identity fingerprint as a secret key to encrypt a predefined watermark, yielding the encrypted watermark that is distinct from the original one. During the copyright authentication stage, the identity fingerprints extracted from AI-generated images serve as the secret keys for decrypting the encrypted watermark. The encryption-decryption pipeline maintains an inherent error-tolerance capability for secret keys, thereby enhancing the reliability of identity fingerprints. Bit-wise watermark recovery provides stronger authentication than threshold-based similarity matching. Critically, the entire process avoids embedding any information into original portraits, thereby achieving visually lossless traceability. The advantages of our method compared to existing embedding-based watermarking methods are summarized as follows:

\begin{itemize}
    \item \textbf{Lossless visual quality:} the non-intrusive framework modifies no copyrighted portraits, avoiding quality degradation and preserving customized generation quality.
    \item \textbf{Strong generalization ability:} the fingerprint encoder separates identity-related features from entire images, enabling generalization across customization methods. 
    \item \textbf{Immunity of purification:} the non-intrusive nature renders any watermark purification attempt ineffective.
\end{itemize}
\section{Related Work}
\label{sec:related_work}
\subsection{Customized Generation based on Reference Images}
Customized generation adapts a pretrained text-to-image diffusion model to a specific subject, identity, or style using only a few examples. Textual Inversion~\cite{gal2022textual} freezes the diffusion backbone and learns only a token embedding, offering efficient but capacity-limited customization. DreamBooth~\cite{ruiz2023dreambooth} instead fine-tunes the model on subject-specific images and uses prior preservation to mitigate language drift and overfitting. Parameter-efficient approaches restrict the optimization space: Custom Diffusion~\cite{kumari2023custom} fine-tunes selected cross-attention layers, LoRA~\cite{hu2022lora} introduces low-rank weight updates, and SVDiff~\cite{han2023svdiff} optimizes singular values while fixing the corresponding vectors.

\subsection{Watermarking for Customized Generation}
Conventional watermarking encodes ownership signals through spatial, transform, or hybrid operations~\cite{cox2002digital,navas2008dwtdctsvd,kumar2019review,shih2003combinational}. Learned systems optimize information embedding and recovery~\cite{tancik2020stegastamp,weng2019highcapacity,zhang2019invisible,zhu2018hidden,jia2022learning}, but semantic and structural changes in customized generation challenge verification.

Generative protection methods explore artificial fingerprints~\cite{yu2021artificial}, diffusion-model watermarking~\cite{zhao2023recipe}, watermark-embedded adversarial examples~\cite{zhu2024watermark}, and frequency-domain signals~\cite{liu2025harnessing}. DiffusionShield~\cite{cui2025diffusionshield} embeds learnable perturbations, FT-Shield~\cite{cui2025ftshield} targets unauthorized fine-tuning, DIAGNOSIS~\cite{wang2024diagnosis} induces memorization through image warping, and SIREN~\cite{li2025siren} improves coating learnability for statistical verification. Wang et al.~\cite{wang2026evaluating} systematically benchmark dataset watermarking for fine-tuning traceability and reveal vulnerabilities to targeted watermark removal. Zero-watermarking derives verification information from intrinsic features without modifying images~\cite{wen2003zero}, with developments in public verifiability~\cite{chen2005copyright} and tensor-based representations~\cite{jiang2020tensor}. For generative settings, Huang et al.~\cite{huang2024disentangled} use disentangled style domains for dataset-use verification, while Rel-Zero~\cite{chen2026relzero} exploits editing-invariant patch relations.

Following this non-embedding paradigm, we combine learned discrete identity fingerprints with mismatch-tolerant watermark encoding and decoding for customized portrait generation.
\section{Methodology}

\begin{figure*}[!t]
    \centering
    \includegraphics[width=1.0\linewidth]{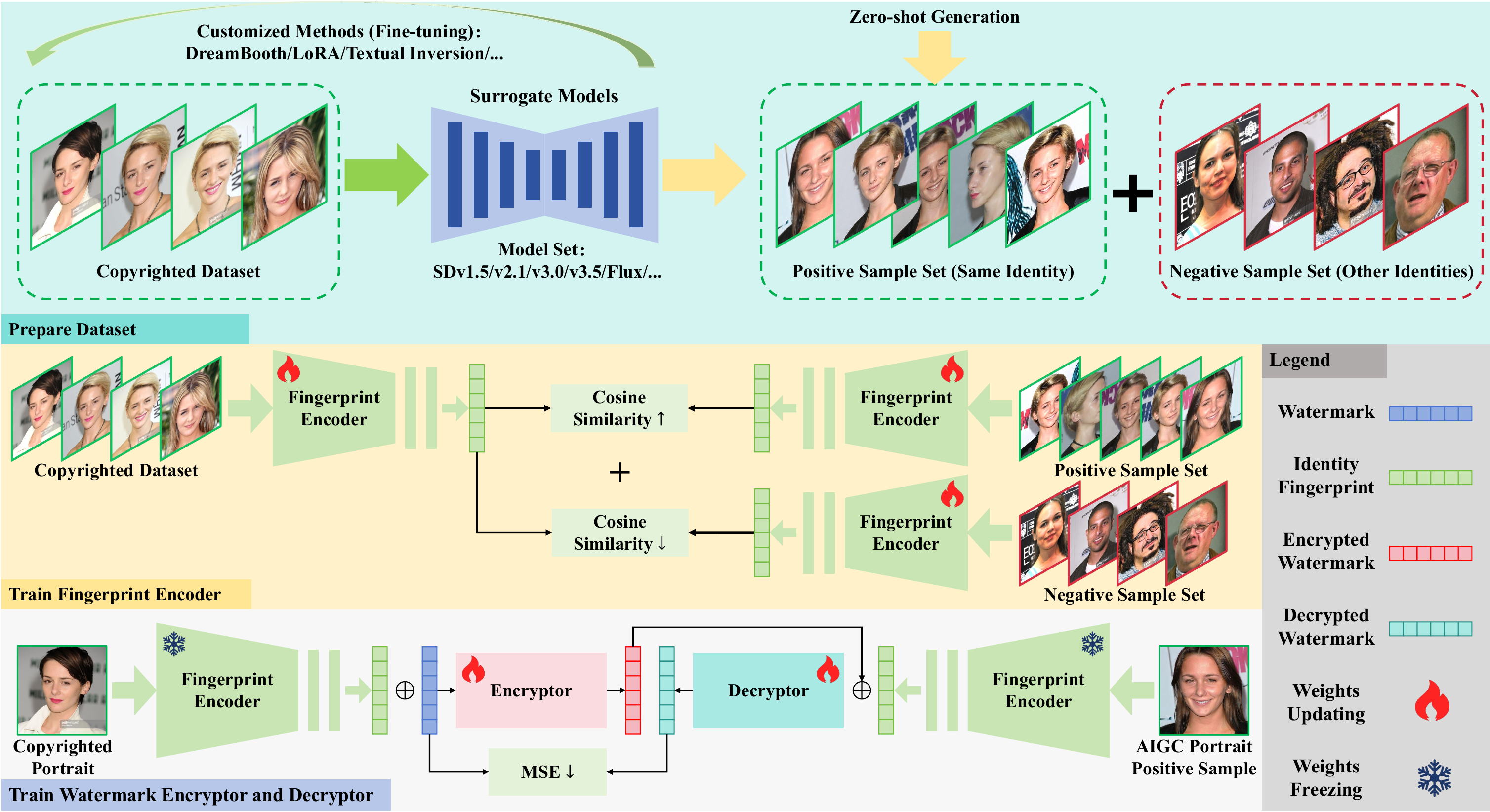}
    \caption{The training workflow of the proposed non-intrusive watermarking for traceability of reference identities in AI-generated images. In the preparation stage, we construct two sample sets: a positive set matching the identity of copyrighted portraits, and a negative set generated using other identities. During fingerprint encoder training, the encoder assigns unique and diverse identity fingerprints to distinct identities. During joint training of the encryptor and decryptor, the encryptor encodes the watermark into an encrypted representation, and the decryptor recovers it using the correct fingerprint.}
    \label{fig:training_pipeline}
\end{figure*}

In this section, we denote the fingerprint encoder by $\mathbf{FE}$, the watermark encryptor by $\mathbf{Enc}$, and the watermark decryptor by $\mathbf{Dec}$. For variables, we define the fingerprint associated with the target identity as $\mathbf{id}_{pos}$, the set of fingerprints corresponding to all other identities as $\{\mathbf{id}_{neg,j}\}_{j=1}^{N}$, the fingerprint extracted from AI-generated images as $\mathbf{id}_{gen}$, the predefined binary watermark vector as $\mathbf{w}_{ori}$, its encrypted counterpart as $\mathbf{w}_{enc}$, and the decrypted watermark as $\mathbf{w}_{dec}$.

\subsection{Overview of Non-intrusive Framework}

\textbf{Watermark Encryption Stage~}As illustrated in Figure~\ref{fig:teaser} (b), the watermark encryption stage comprises two separated steps: fingerprint extraction and watermark encryption.

Given a copyrighted portrait $I_{pos}$ associated with the target identity, the fingerprint encoder $\mathbf{FE}$ maps it to an identity fingerprint $\mathbf{id}_{pos}$, formulated as a 64-dimensional integer-valued vector. This process can be formalized as follows:
\begin{equation}
\mathbf{id}_{pos}
=
\mathbf{FE}
\left(
I_{pos}
\right).
\label{eq:calibrated_embedding}
\end{equation}
For all images associated with the same identity, the extracted identity fingerprint is deterministic and identical. Subsequently, we predefine a binary watermark vector $\mathbf{w}_{ori}$. In contrast to embedding $\mathbf{w}_{ori}$ into copyrighted portraits, our non-intrusive framework treats $\mathbf{w}_{ori}$ as authentication-requiring information: access is granted only upon successful verification. The watermark encryptor $\mathbf{Enc}$ transforms $\mathbf{w}_{ori}$ into an encrypted representation $\mathbf{w}_{enc}$, formally defined as:
\begin{equation}
\mathbf{w}_{enc}
=
\mathbf{Enc}
\left(
\mathbf{w}_{ori},\mathbf{id}_{pos}
\right),
\label{eq:calibrated_embedding}
\end{equation}
where the identity fingerprint $\mathbf{id}_{pos}$ serves as a secret key.

In conclusion, the watermark encryption stage pursues two complementary objectives: cryptographic obfuscation and encryption diversity. The first objective ensures that using the fingerprint associated with any identity, the encrypted representation $\mathbf{w}_{enc}$ remains mathematically distinguishable from $\mathbf{w}_{ori}$. The second objective guarantees that encrypted representations $\mathbf{w}_{enc}$ derived from distinct identities are statistically independent, thereby eliminating the risk of cross-identity authentication.
\\
\textbf{Copyright Authentication Stage~}The objective of this stage is to determine whether AI-generated portraits incorporate identities derived from privately held copyrighted portraits as reference sources of customized generation. Given a suspicious AI-generated image $I_{gen}$, the fingerprint encoder $\mathbf{FE}$ extracts an identity fingerprint $\mathbf{id}_{gen}$ whose dimension matches that of the target identity fingerprint $\mathbf{id}_{pos}$. This process can be formalized as follows:
\begin{equation}
\mathbf{id}_{gen}
=
\mathbf{FE}
\left(
I_{gen}
\right).
\label{eq:calibrated_embedding}
\end{equation}

Subsequently, the extracted identity fingerprint $\mathbf{id}_{gen}$ serves as a secret key to decrypt the predefined watermark:
\begin{equation}
\mathbf{w}_{dec}
=
\mathbf{Dec}
\left(
\mathbf{w}_{enc},\mathbf{id}_{gen}
\right).
\label{eq:calibrated_embedding}
\end{equation}

If the decrypted watermark $\mathbf{w}_{dec}$ matches the original watermark $\mathbf{w}_{ori}$ within a predefined error tolerance threshold, it can be concluded that the generated image was synthesized with reference to the target identity.

In conclusion, the objective of this stage is to ensure robust watermark recovery under a predefined error-tolerance threshold $s$. Specifically, given a target identity, the decrypted watermark $\mathbf{w}_{dec}$ is guaranteed to be perfectly recovered only if the Hamming distance between the extracted identity fingerprint $\mathbf{id}_{gen}$ and the target fingerprint $\mathbf{id}_{pos}$ associated with that identity is less than or equal to $s$. Conversely, if the Hamming distance exceeds $s$, the recovered watermark degenerates into a random binary vector.

\subsection{Training of Fingerprint Encoder}
\begin{figure}[!t]
    \centering
    \includegraphics[width=1.0\linewidth]{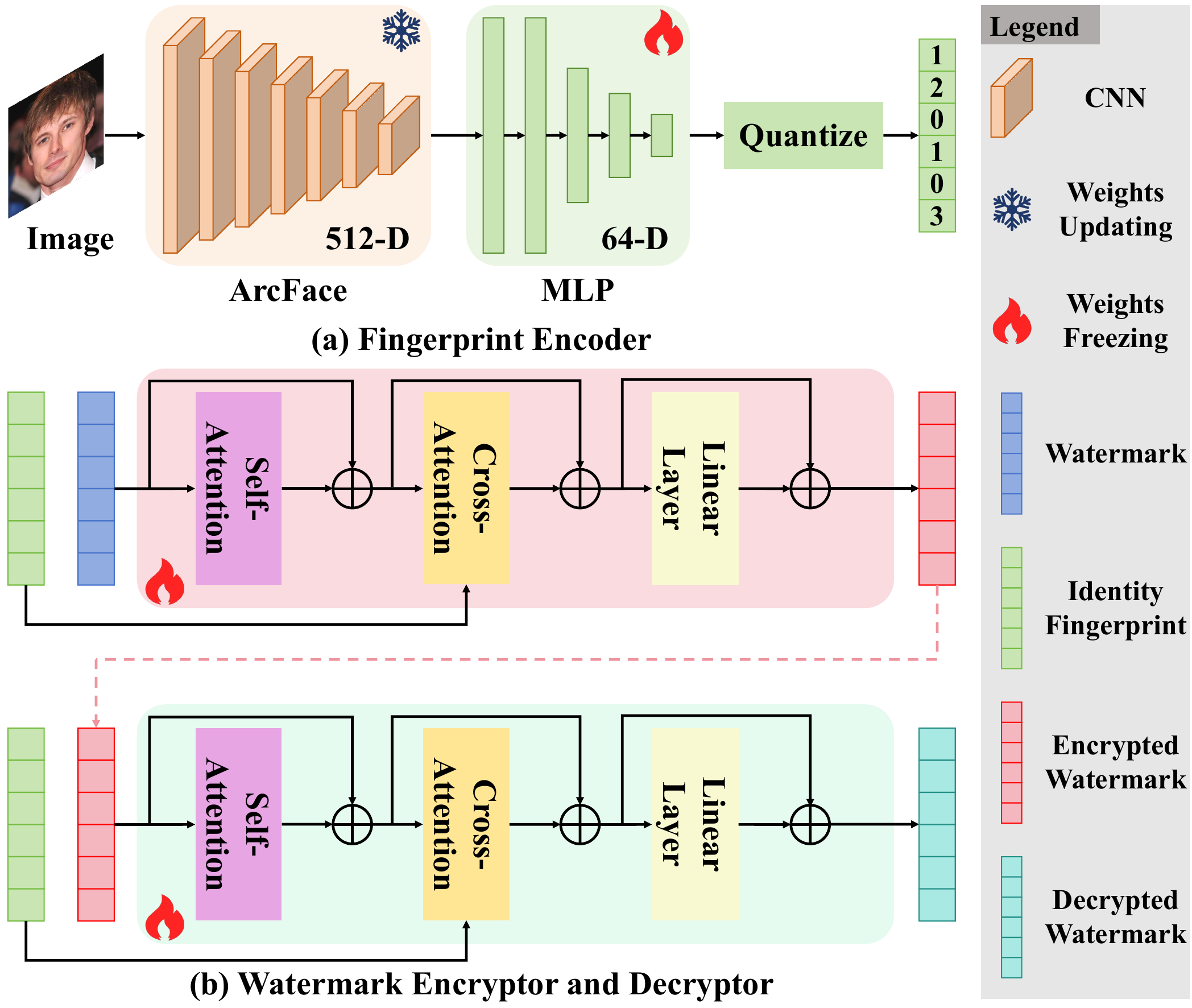}
    \caption{The modules of the proposed framework: (a) the fingerprint encoder, (b) the watermark encryptor and watermark decryptor.}
    \label{fig:module}
\end{figure}

As demonstrated in Figure~\ref{fig:module} (a), the fingerprint encoder is a lightweight convolutional neural network architecture composed of three key components: an ArcFace-based backbone network, a multilayer perceptron (MLP)-based projection network, and a quantization module. 

As a well-established face recognition model, the pretrained ArcFace model demonstrates strong capability in extracting identity-related features, thereby serving as a effective backbone for our fingerprint encoder. However, directly adopting the identity embeddings encoded by pretrained ArcFace model as identity fingerprints entails two critical limitations. First, the identity embedding dimensionality is excessively high relative to the current identity scale, introducing substantial redundancy. This redundancy unnecessarily expands the dimensionality of the encryption space, thereby increasing the risk of overfitting in both the encryptor and the decryptor. Second, the objective of face recognition systems is to maximize the identity similarity across variations in age, facial expression, and pose. Such systems inherently preclude bit-wise identical fingerprint mapping, which conflicts with the cryptographic requirement of bit-wise exact recovery in encryption and decryption protocols.

To address the dimensionality redundancy, we introduce the multilayer perceptron (MLP)-based projection network to compress the ArcFace identity embeddings into a lower-dimensional space (64-dimensional). Therefore, the unquantized identity fingerprint corresponding to the target identity can be formulated as follows:
\begin{equation}
\hat{\mathbf{id}}_{pos}
=
\mathbf{MLP}
\left(
\mathbf{ArcFace}
\left(
\mathrm{Norm}(I_{pos})
\right)
\right),
\label{eq:calibrated_embedding}
\end{equation}
where $\mathrm{Norm}$ represents the resolution normalization operation via face alignment. To ensure numerical compatibility with watermark representations, we propose a quantization module that maps $\hat{\mathbf{id}}_{pos}$ to an integer-valued vector. This module consists of clamping and rounding operations:  
\begin{equation}
\mathbf{id}_{pos}
=
\mathrm{Round}
\left(
\mathrm{Clamp}
\left(
\hat{\mathbf{id}}_{pos},-c,+c
\right)
\right),
\label{eq:calibrated_embedding}
\end{equation}
where $c$ is the threshold value of clamping operation. In our implementation, We employ the Straight-Through Estimator (STE) to facilitate gradient-based optimization across rounding operations, which are inherently non-differentiable:
\begin{equation}
\mathbf{id}_{pos}
=\hat{\mathbf{id}}_{pos}+
\mathrm{Detach}(\mathrm{Round}
\left(
\hat{\mathbf{id}}_{pos}
\right)-\hat{\mathbf{id}}_{pos}),
\label{eq:calibrated_embedding}
\end{equation}
where $\mathrm{Detach}$ denotes removing the selected operation from the backpropagation path.

To ensure bit-wise identical fingerprint mapping for samples of the same identity and sufficient discriminability across different identities, the fingerprint encoder is optimized to minimize the Hamming distance between positive sample pairs (i.e., samples sharing the same identity) while maximizing the Hamming distance between positive and negative sample pairs (i.e., samples from distinct identities). The former objective can be formulated as an unsupervised manner:
\begin{equation}
\mathcal{L}_{pos}
=||\mathbf{id}_{pos,i},\mathbf{id}_{pos,j}||_2,
\label{eq:calibrated_embedding}
\end{equation}
where $(\mathbf{id}_{pos,i},\mathbf{id}_{pos,j})$ represents a random positive sample pair. The latter objective can be formulated as the following margin loss function:
\begin{equation}
\mathcal{L}_{neg}
=\mathrm{max}(m_{1}-||\mathbf{id}_{pos,i}-\mathbf{id}_{neg,j}||_2,0),
\label{eq:calibrated_embedding}
\end{equation}
where $(\mathbf{id}_{pos,i},\mathbf{id}_{neg,j})$ represents the positive-negative sample pair and $m_{1}$ is a margin hyperparameter. $\mathbf{id}_{neg,j}$ is a random sample from the negative identity fingerprint set $\{\mathbf{id}_{neg,j}\}_{j=1}^{N}$. The overall loss function for training the fingerprint encoder is a weighted sum of $\mathcal{L}_{pos}$ and $\mathcal{L}_{neg}$:
\begin{equation}
\mathcal{L}_{fe}
=\lambda_1\mathcal{L}_{pos}+\lambda_2\mathcal{L}_{neg},
\label{eq:calibrated_embedding}
\end{equation}
where $\lambda_1$ and $\lambda_2$ are weighting hyperparameters. The optimization process is illustrated in Figure~\ref{fig:training_pipeline}.

\subsection{Training of Encryptor and Decryptor}
As demonstrated in Figure~\ref{fig:module} (b), the watermark encryptor and decryptor are Transformer-based models that share identical architectures but employ distinct sets of weights. The input to both the encryptor and the decryptor is a 128-dimensional vector concatenated with the 64-dimensional watermark vector and the 64-dimensional fingerprint vector. The output is a 64-dimensional watermark vector representing either the encrypted or decrypted result. Due to the relatively low dimensionality of the encryption space, the encryptor and decryptor each consist of a self-attention module, a cross-attention module, a projection linear layer, and their associated normalization layers, which is designed explicitly to mitigate overfitting.

The optimization objective of the watermark encryptor is to maximize the Hamming distance between the encrypted watermark produced using the target fingerprint $\mathbf{id}_{pos}$ as the secret key and the original watermark $\mathbf{w}_{ori}$. To prevent overfitting to the encryption task during joint training of the encryptor and decryptor, we implement this optimization objective as a margin loss function. Moreover, to avoid proportional scaling of the encrypted watermark relative to the original watermark, we incorporate a cosine-similarity-based regularization term into the overall loss function, which is formalized as follows:
\begin{equation}
\begin{aligned}
\mathcal{L}_{enc}=&max(m_{2}-||\mathbf{Enc}(\mathbf{w}_{ori},\mathbf{id}_{pos})-\mathbf{w}_{ori}||_2,0)+\\
&\lambda_{scale}\mathbf{CosSim}(\mathbf{Enc}(\mathbf{w}_{ori},\mathbf{id}_{pos}), \mathbf{w}_{ori}),
\end{aligned}
\label{eq:loss_enc}
\end{equation}
%
where $m_{2}$ is a margin hyperparameter and $\lambda_{scale}$ is a weighting hyperparameter.

In contrast to the encryptor training, the optimization objective of the watermark decryptor is to minimize the Hamming distance between the decrypted watermark produced using the target fingerprint $\mathbf{id}'_{pos}$ as the secret key and the original watermark $\mathbf{w}_{ori}$, while ensuring erroneous decryption outputs for all other fingerprints $\{\mathbf{id}_{neg,j}\}_{j=1}^{N}$. During training, $\mathbf{id}'_{pos}$ is generated by replacing $n$ randomly selected bits in $\mathbf{id}_{pos}$ with uniformly sampled integer values. The sampling range is between the global minimum and maximum values of identity fingerprints across all identities. This operation introduces decryption tolerance, thereby relaxing the stringent requirement that fingerprint encoders must extract bit-wise identical fingerprints from all images synthesized by the same identity. The above optimization objective is formulated as follows:
\begin{equation}
\begin{aligned}
&\mathcal{L}_{dec}=||\mathbf{Dec}(\mathbf{w}_{enc},\mathbf{id}'_{pos})-\mathbf{w}_{ori}||_2+\\
&\frac{1}{N}\sum^{N}_{j=1}max(m_{3}-||\mathbf{Dec}(\mathbf{w}_{enc},\mathbf{id}_{neg,j})-\mathbf{w}_{ori}||_2,0)
\end{aligned}
\label{eq:loss_dec}
\end{equation}
%
Finally, the joint optimization objective for training the watermark encryptor and decryptor is defined as a weighted sum of $\mathcal{L}_{enc}$ and $\mathcal{L}_{dec}$:
\begin{equation}
\mathcal{L}_{ed}
=\lambda_3\mathcal{L}_{enc}+\lambda_4\mathcal{L}_{dec}.
\label{eq:calibrated_embedding}
\end{equation}
\begin{table*}[!t]
\footnotesize
\definecolor{datasetC}{HTML}{2166AC}
\definecolor{datasetV}{HTML}{B35806}
\setlength{\tabcolsep}{3pt}
\renewcommand{\arraystretch}{1}
\centering
\caption{Comparison results of existing methods and our method across diverse diffusion model versions and distinct customization methods on the CelebA-HQ (\textcolor{datasetC}{$\boldsymbol{\mathcal{C}}$}) and VGGFace2 (\textcolor{datasetV}{$\boldsymbol{\mathcal{V}}$}) datasets. \textit{Italicized} and \underline{underlined} entries represent the results for the "clean" control condition, \textbf{bolded} entries represent the best results, rows with a shaded background correspond to our method. $\infty$ indicates no pixel modification to the original image. Since Huang et al. and Rel-Zero do not modify the source images, their FID entries reuse the corresponding Clean values, identical generated samples and the same FID evaluation protocol.}
\label{tab_finetuning}
\begin{adjustbox}{max width=\textwidth,center}
\begin{tabular}{c l cccccc cccccc cccccc}
\toprule
\multicolumn{1}{c}{\multirow{3}{*}[-1ex]{\textbf{Arch}}} & \multicolumn{1}{c}{\multirow{3}{*}[-1ex]{\textbf{Method}}} &
\multicolumn{6}{c}{\textbf{LoRA}} &
\multicolumn{6}{c}{\textbf{DreamBooth}} &
\multicolumn{6}{c}{\textbf{IP-Adapter}} \\
\cmidrule(lr){3-8}\cmidrule(lr){9-14}\cmidrule(lr){15-20}
& & \multicolumn{2}{c}{\textbf{PSNR$\uparrow$}} & \multicolumn{2}{c}{\textbf{FID$\downarrow$}} & \multicolumn{2}{c}{\makecell{\textbf{Accuracy(\%)$\uparrow$}}}
& \multicolumn{2}{c}{\textbf{PSNR$\uparrow$}} & \multicolumn{2}{c}{\textbf{FID$\downarrow$}} & \multicolumn{2}{c}{\makecell{\textbf{Accuracy(\%)$\uparrow$}}}
& \multicolumn{2}{c}{\textbf{PSNR$\uparrow$}} & \multicolumn{2}{c}{\textbf{FID$\downarrow$}} & \multicolumn{2}{c}{\makecell{\textbf{Accuracy(\%)$\uparrow$}}} \\
\cmidrule(lr){3-4}\cmidrule(lr){5-6}\cmidrule(lr){7-8}
\cmidrule(lr){9-10}\cmidrule(lr){11-12}\cmidrule(lr){13-14}
\cmidrule(lr){15-16}\cmidrule(lr){17-18}\cmidrule(lr){19-20}
& & \textcolor{datasetC}{$\boldsymbol{\mathcal{C}}$} & \textcolor{datasetV}{$\boldsymbol{\mathcal{V}}$} & \textcolor{datasetC}{$\boldsymbol{\mathcal{C}}$} & \textcolor{datasetV}{$\boldsymbol{\mathcal{V}}$} & \textcolor{datasetC}{$\boldsymbol{\mathcal{C}}$} & \textcolor{datasetV}{$\boldsymbol{\mathcal{V}}$}
& \textcolor{datasetC}{$\boldsymbol{\mathcal{C}}$} & \textcolor{datasetV}{$\boldsymbol{\mathcal{V}}$} & \textcolor{datasetC}{$\boldsymbol{\mathcal{C}}$} & \textcolor{datasetV}{$\boldsymbol{\mathcal{V}}$} & \textcolor{datasetC}{$\boldsymbol{\mathcal{C}}$} & \textcolor{datasetV}{$\boldsymbol{\mathcal{V}}$}
& \textcolor{datasetC}{$\boldsymbol{\mathcal{C}}$} & \textcolor{datasetV}{$\boldsymbol{\mathcal{V}}$} & \textcolor{datasetC}{$\boldsymbol{\mathcal{C}}$} & \textcolor{datasetV}{$\boldsymbol{\mathcal{V}}$} & \textcolor{datasetC}{$\boldsymbol{\mathcal{C}}$} & \textcolor{datasetV}{$\boldsymbol{\mathcal{V}}$} \\
\hline
\multirow{8}{*}{\textbf{SD2.1}} & \underline{\textit{Clean}} & \underline{$\infty$} & \underline{$\infty$} & \underline{\textit{55.06}} & \underline{\textit{59.81}} & \underline{\textit{N/A}} & \underline{\textit{N/A}} & \underline{$\infty$} & \underline{$\infty$} & \underline{\textit{70.80}} & \underline{\textit{67.50}} & \underline{\textit{N/A}} & \underline{\textit{N/A}} & \underline{$\infty$} & \underline{$\infty$} & \underline{\textit{44.13}} & \underline{\textit{46.06}} & \underline{\textit{N/A}} & \underline{\textit{N/A}} \\
 & DIAGNOSIS\cite{wang2024diagnosis} & 28.50 & 28.80 & 76.46 & 80.96 & 41.30 & 60.10 & 28.50 & 28.80 & 72.36 & 69.67 & 12.00 & 72.70 & 28.50 & 28.80 & 47.78 & 46.01 & 22.80 & 65.00 \\
 & DiffusionShield\cite{cui2025diffusionshield} & 33.56 & 33.44 & 85.29 & 77.50 & 56.22 & 55.80 & 33.56 & 33.44 & 81.90 & 74.33 & 56.87 & 56.72 & 33.56 & 33.44 & 43.57 & 45.44 & 56.90 & 56.86 \\
 & WatermarkDM\cite{zhao2023recipe} & 33.07 & 32.11 & 95.11 & 89.75 & 55.12 & 50.65 & 33.07 & 32.11 & 90.57 & 77.28 & 55.37 & 67.01 & 33.07 & 32.11 & 43.45 & 46.08 & 50.39 & 49.77 \\
 & SIREN\cite{li2025siren} & 42.02 & 37.84 & 48.43 & 57.77 & 46.53 & \textbf{99.80} & 42.02 & 37.84 & 66.60 & 66.97 & 53.57 & \textbf{98.04} & 42.02 & 37.84 & 43.08 & 45.22 & 53.40 & 54.14 \\
 \cline{2-20}
 & Huang et al.~\cite{huang2024disentangled} & $\infty$ & $\infty$ & 55.06 & 59.81 & 99.81 & 97.59 & $\infty$ & $\infty$ & 70.80 & 67.50 & 99.83 & 96.31 & $\infty$ & $\infty$ & 44.13 & 46.06 & 95.80 & 96.71 \\
 & Rel-Zero~\cite{chen2026relzero} & $\infty$ & $\infty$ & 55.06 & 59.81 & 97.55 & 97.43 & $\infty$ & $\infty$ & 70.80 & 67.50 & 96.84 & 95.71 & $\infty$ & $\infty$ & 44.13 & 46.06 & 96.82 & 95.45 \\
 \rowcolor{gray!10}
 \cellcolor{white} & \textbf{Ours} & $\infty$ & $\infty$ & 55.06 & 59.81 & \textbf{100.0} & 98.41 & $\infty$ & $\infty$ & 70.80 & 67.50 & \textbf{100.0} & 96.88 & $\infty$ & $\infty$ & 44.13 & 46.06 & \textbf{100.0} & \textbf{97.78} \\
\hline
\multirow{8}{*}{\textbf{SD3.5}} & Clean & \underline{$\infty$} & \underline{$\infty$} & \underline{\textit{38.99}} & \underline{\textit{53.00}} & \underline{\textit{N/A}} & \underline{\textit{N/A}} & \underline{$\infty$} & \underline{$\infty$} & \underline{\textit{38.37}} & \underline{\textit{50.29}} & \underline{\textit{N/A}} & \underline{\textit{N/A}} & \underline{$\infty$} & \underline{$\infty$} & \underline{\textit{108.15}} & \underline{\textit{119.37}} & \underline{\textit{N/A}} & \underline{\textit{N/A}} \\
 & DIAGNOSIS\cite{wang2024diagnosis} & 28.50 & 28.80 & 47.62 & 58.31 & 93.30 & 88.80 & 28.50 & 28.80 & 39.45 & 55.75 & 71.20 & 28.80 & 28.50 & 28.80 & 111.68 & 122.86 & 50.00 & 51.33 \\
 & DiffusionShield\cite{cui2025diffusionshield} & 33.56 & 33.44 & 49.06 & 61.02 & 60.92 & 57.95 & 33.56 & 33.44 & 41.87 & 61.05 & 56.39 & 58.29 & 33.56 & 33.44 & 138.22 & 157.83 & 55.80 & 55.46 \\
 & WatermarkDM\cite{zhao2023recipe} & 33.07 & 32.11 & 41.53 & 56.92 & 83.41 & 51.03 & 33.07 & 32.11 & 40.44 & 52.27 & 86.13 & 82.97 & 33.07 & 32.11 & 111.82 & 124.68 & 50.23 & 50.76 \\
 & SIREN\cite{li2025siren} & 42.02 & 37.84 & 42.14 & 52.91 & 2.77 & \textbf{100.0} & 42.02 & 37.84 & 40.31 & 53.37 & 53.35 & 89.97 & 42.02 & 37.84 & 111.67 & 119.09 & 51.54 & 37.77 \\
 \cline{2-20}
 & Huang et al.~\cite{huang2024disentangled} & $\infty$ & $\infty$ & 38.99 & 53.00 & 97.17 & 98.45 & $\infty$ & $\infty$ & 38.37 & 50.29 & 99.84 & 98.66 & $\infty$ & $\infty$ & 108.15 & 119.37 & 96.02 & 95.39 \\
 & Rel-Zero~\cite{chen2026relzero} & $\infty$ & $\infty$ & 38.99 & 53.00 & 96.92 & 98.36 & $\infty$ & $\infty$ & 38.37 & 50.29 & 98.81 & 98.48 & $\infty$ & $\infty$ & 108.15 & 119.37 & 96.11 & 95.29 \\
 \rowcolor{gray!10}
 \cellcolor{white} & \textbf{Ours} & $\infty$ & $\infty$ & 38.99 & 53.00 & \textbf{98.67} & 98.65 & $\infty$ & $\infty$ & 38.37 & 50.29 & \textbf{100.0} & \textbf{100.0} & $\infty$ & $\infty$ & 108.15 & 119.37 & \textbf{96.72} & \textbf{95.95} \\
\hline
\multirow{8}{*}{\textbf{SDXL}} & Clean & \underline{$\infty$} & \underline{$\infty$} & \underline{\textit{39.99}} & \underline{\textit{61.17}} & \underline{\textit{N/A}} & \underline{\textit{N/A}} & \underline{$\infty$} & \underline{$\infty$} & \underline{\textit{43.07}} & \underline{\textit{54.75}} & \underline{\textit{N/A}} & \underline{\textit{N/A}} & \underline{$\infty$} & \underline{$\infty$} & \underline{\textit{73.60}} & \underline{\textit{69.41}} & \underline{\textit{N/A}} & \underline{\textit{N/A}} \\
 & DIAGNOSIS\cite{wang2024diagnosis} & 28.50 & 28.80 & 58.75 & 58.31 & 78.90 & 26.20 & 28.50 & 28.80 & 61.87 & 77.97 & 21.90 & \textbf{99.50} & 28.50 & 28.80 & 101.54 & 74.63 & 71.20 & 42.60 \\
 & DiffusionShield\cite{cui2025diffusionshield} & 33.56 & 33.44 & 44.71 & 61.02 & 56.41 & 57.95 & 33.56 & 33.44 & 49.98 & 66.60 & 56.97 & 56.82 & 33.56 & 33.44 & 119.44 & 96.11 & 56.25 & 56.28 \\
 & WatermarkDM\cite{zhao2023recipe} & 33.07 & 32.11 & 38.49 & 73.87 & 63.34 & 49.84 & 33.07 & 32.11 & 44.85 & 58.86 & 56.11 & 53.32 & 33.07 & 32.11 & 94.71 & 83.79 & 50.95 & 49.85 \\
 & SIREN\cite{li2025siren} & 42.02 & 37.84 & 29.69 & 47.42 & 13.23 & \textbf{99.96} & 42.02 & 37.84 & 44.79 & 60.54 & 23.90 & 92.10 & 42.02 & 37.84 & 79.72 & 74.18 & 51.16 & 52.79 \\
 \cline{2-20}
 & Huang et al.~\cite{huang2024disentangled} & $\infty$ & $\infty$ & 39.99 & 61.17 & 97.49 & 98.86 & $\infty$ & $\infty$ & 43.07 & 54.75 & 97.92 & 98.32 & $\infty$ & $\infty$ & 73.60 & 69.41 & 98.23 & 97.78 \\
 & Rel-Zero~\cite{chen2026relzero} & $\infty$ & $\infty$ & 39.99 & 61.17 & 97.88 & 98.40 & $\infty$ & $\infty$ & 43.07 & 54.75 & 98.02 & 98.33 & $\infty$ & $\infty$ & 73.60 & 69.41 & 97.94 & 97.93 \\
 \rowcolor{gray!10}
 \cellcolor{white} & \textbf{Ours} & $\infty$ & $\infty$ & 39.99 & 61.17 & \textbf{98.46} & 98.67 & $\infty$ & $\infty$ & 43.07 & 54.75 & \textbf{98.46} & 98.63 & $\infty$ & $\infty$ & 73.60 & 69.41 & \textbf{98.48} & \textbf{98.77} \\
\bottomrule
\end{tabular}
\end{adjustbox}
\centering
\label{tab:compare}
\end{table*}

\section{Experiments}

\subsection{Experimental Settings}

\textbf{Dataset~} We use the benchmark dataset introduced in Anti-DreamBooth~\cite{van2023anti}, comprising 50 identities selected from CelebA-HQ~\cite{liu2015faceattributes, karras2018progressive} and another 50 from VGGFace2~\cite{cao2018vggface2}. Each identity is represented by 12–15 high-resolution portraits ($512\times512$), which are evenly divided into three sets: Set A, Set B, and Set C. Our fingerprint encoder processes face-aligned facial crops resized to $112\times112$.

\noindent\textbf{Foundational Model Selection~} 
As the most widely adopted open-source text-to-image model, Stable Diffusion serves as the foundational architecture of our experiments. To assess the generalization of the proposed method across diverse Stable Diffusion~\cite{rombach2022high} variants, we employ three architecturally distinct model versions for customized image generation: SD-v2.1, SDXL~\cite{podell2024sdxl}, and SD-v3.5~\cite{esser2024scaling}.

\noindent\textbf{Customization Method Selection~} 
To assess the generalization of the proposed method across diverse methods of customized image generation. We prioritize methods that accurately preserve identity features of reference portraits. Thus, although customization methods like Textual Inversion~\cite{gal2022textual} excel in non-portrait customization, their weak identity fidelity excludes them from our experiments. For fine-tuning–based customization methods, we select LoRA~\cite{hu2022lora} and DreamBooth~\cite{ruiz2023dreambooth}. For zero-shot methods that leverage a single portrait as a reference, we select IP-Adapter FaceID~\cite{ye2023ip-adapter}. We systematically evaluate the traceability performance of each method under these three customization methods across the above three foundational diffusion models: SD-v2.1, SDXL, and SD-v3.5. In addition, we complement two customization methods designed for specific foundational models: the open-source PhotoMaker~\cite{li2024photomaker} and the closed-source GPT-Image-2~\cite{openai2026gptimage2}. These two methods only require one reference image.

\noindent\textbf{Comparison Methods~} Our comparison set comprises four embedding-based methods and two zero-watermarking methods. The embedding-based methods are DiffusionShield~\cite{cui2025diffusionshield}, DIAGNOSIS~\cite{wang2024diagnosis}, WatermarkDM~\cite{zhao2023recipe}, and SIREN~\cite{li2025siren}. DiffusionShield and WatermarkDM embed predefined multi-bit watermarks into source images and recover them from generated images, whereas DIAGNOSIS and SIREN detect learned protective patterns through statistical hypothesis testing. The zero-watermarking methods are the implicit $z$-watermarking method of Huang et al.~\cite{huang2024disentangled} and Rel-Zero~\cite{chen2026relzero}. Huang et al. construct watermarks in a disentangled style domain for dataset-use verification, while Rel-Zero exploits editing-invariant relations between image patches. These zero-watermarking methods derive verification information without modifying the source images.

\noindent\textbf{Evaluation Metrics~} We comprehensively evaluate each method along three dimensions: (1) fidelity to the original copyrighted portraits, (2) perceptual quality of the generated images, and (3) traceability performance. We evaluate fidelity to the original copyrighted portraits using Peak Signal-to-Noise Ratio (PSNR), generation quality using Fréchet Inception Distance (FID), and traceability performance using recovery accuracy. For WatermarkDM, DiffusionShield, and our method, the recovery accuracy represents the bit-wise accuracy of watermark recovery. For DIAGNOSIS and SIREN, the recovery accuracy represents the probability based on statistical hypothesis testing.

\noindent\textbf{Training Configuration~} Before training, we apply each of the above customization methods to generate 100 diverse images per identity. These images are generated using semantically distinct textual prompts to ensure comprehensive coverage of generative behavior across textual variations. When training the fingerprint encoder, we construct a contrastive batch at each iteration: the positive batch comprises generated images associated with the same identity, while the negative batch is randomly selected from generated images of all other identities. During joint training of the encryptor and decryptor, we set the error-tolerant bit number $n$ to 5, i.e., successful decryption is achieved when the number of mismatched bits between the identity fingerprint $\mathbf{id}'_{pos}$ used for decryption (Eq.~\ref{eq:loss_dec}) and the original identity fingerprint $\mathbf{id}_{pos}$ used for encryption (Eq.~\ref{eq:loss_enc}) does not exceed 5.

\begin{table}[!t]
\scriptsize
\setlength{\tabcolsep}{3pt}
\renewcommand{\arraystretch}{0.9}
\centering
\caption{Generalization to unseen portrait generation methods: PhotoMaker V2 and the closed-source GPT-Image-2. For version context, the public model snapshot used in our experiments was \texttt{gpt-image-2-2026-04-21}.}
\label{tab_standalone_personalization}
\begin{adjustbox}{width=0.45\textwidth}
\begin{tabular}{ll cc cc}
\toprule
\multirow{2.5}{*}{\textbf{Dataset}} & \multirow{2.5}{*}{\textbf{Method}} &
\multicolumn{2}{c}{\textbf{PhotoMaker}} &
\multicolumn{2}{c}{\textbf{GPT-Image-2}} \\
\cmidrule(lr){3-4}\cmidrule(lr){5-6}
& & \textbf{FID$\downarrow$} & \makecell{\textbf{Acc(\%)$\uparrow$}}
 & \textbf{FID$\downarrow$} & \makecell{\textbf{Acc(\%)$\uparrow$}} \\
\midrule
\multirow{6}{*}{\makecell{\textbf{CelebA}\\\textbf{-HQ}}}
 & \underline{\textit{Clean}} & \underline{\textit{190.36}} & \underline{\textit{N/A}} & \underline{\textit{64.04}} & \underline{\textit{N/A}} \\
 & DIAGNOSIS\cite{wang2024diagnosis} & 191.09 & 24.80 & 66.72 & 41.30 \\
 & DiffusionShield\cite{cui2025diffusionshield} & 192.13 & 56.78 & 69.35 & 56.86 \\
 & WatermarkDM\cite{zhao2023recipe} & 190.72 & 52.02 & 67.91 & 60.30 \\
 & SIREN\cite{li2025siren} & 190.44 & 53.12 &  65.28 & 61.21 \\
 \rowcolor{gray!10}
 \cellcolor{white} & Ours & 190.36 & \textbf{93.75} & 64.04 & \textbf{94.23} \\
\midrule
\multirow{6}{*}{\makecell{\textbf{VGG}\\\textbf{Face2}}}
 & \textit{\underline{Clean}} & \underline{\textit{151.51}} & \underline{\textit{N/A}} & \underline{\textit{63.00}} & \underline{\textit{N/A}} \\
 & DIAGNOSIS\cite{wang2024diagnosis} & 147.13 & 36.80 & 65.40 & 38.70 \\
 & DiffusionShield\cite{cui2025diffusionshield} & 152.44 & 56.84 & 67.18 & 59.91 \\
 & WatermarkDM\cite{zhao2023recipe} & 154.81 & 47.93 & 66.21 & 45.32 \\
 & SIREN\cite{li2025siren} & 154.30 & 51.90 & 64.57 & 58.55 \\
 \rowcolor{gray!10}
 \cellcolor{white} & Ours & 151.51 & \textbf{96.49} & 63.00 & \textbf{95.92} \\
\bottomrule
\end{tabular}
\end{adjustbox}
\centering
\label{tab:compare2}
\end{table}

\begin{table*}[!t]
\footnotesize
\definecolor{datasetC}{HTML}{2166AC}
\definecolor{datasetV}{HTML}{B35806}
\setlength{\tabcolsep}{3pt}
\renewcommand{\arraystretch}{0.9}
\centering
\caption{Robustness results against diverse post-processing operations on CelebA-HQ (\textcolor{datasetC}{$\boldsymbol{\mathcal{C}}$}) and VGGFace2 (\textcolor{datasetV}{$\boldsymbol{\mathcal{V}}$}).}
\label{tab:distortion}
\begin{adjustbox}{max width=\textwidth,center}
\begin{tabular}{l *{16}{c}}
\toprule
\multicolumn{1}{c}{\multirow{3}{*}[-1ex]{\textbf{Method}}} & \multicolumn{4}{c}{\textbf{Blur}} & \multicolumn{4}{c}{\textbf{Noise}} & \multicolumn{4}{c}{\textbf{JPEG}} & \multicolumn{4}{c}{\textbf{Purification}} \\[-1.5pt]
\cmidrule(lr){2-5}\cmidrule(lr){6-9}\cmidrule(lr){10-13}\cmidrule(lr){14-17}
& \multicolumn{2}{c}{\textbf{FID$\downarrow$}} & \multicolumn{2}{c}{\textbf{Accuracy(\%)$\uparrow$}} & \multicolumn{2}{c}{\textbf{FID$\downarrow$}} & \multicolumn{2}{c}{\textbf{Accuracy(\%)$\uparrow$}} & \multicolumn{2}{c}{\textbf{FID$\downarrow$}} & \multicolumn{2}{c}{\textbf{Accuracy(\%)$\uparrow$}} & \multicolumn{2}{c}{\textbf{FID$\downarrow$}} & \multicolumn{2}{c}{\textbf{Accuracy(\%)$\uparrow$}} \\[-1.5pt]
\cmidrule(lr){2-3}\cmidrule(lr){4-5}\cmidrule(lr){6-7}\cmidrule(lr){8-9}\cmidrule(lr){10-11}\cmidrule(lr){12-13}\cmidrule(lr){14-15}\cmidrule(lr){16-17}
& \textcolor{datasetC}{$\boldsymbol{\mathcal{C}}$} & \textcolor{datasetV}{$\boldsymbol{\mathcal{V}}$} & \textcolor{datasetC}{$\boldsymbol{\mathcal{C}}$} & \textcolor{datasetV}{$\boldsymbol{\mathcal{V}}$} & \textcolor{datasetC}{$\boldsymbol{\mathcal{C}}$} & \textcolor{datasetV}{$\boldsymbol{\mathcal{V}}$} & \textcolor{datasetC}{$\boldsymbol{\mathcal{C}}$} & \textcolor{datasetV}{$\boldsymbol{\mathcal{V}}$} & \textcolor{datasetC}{$\boldsymbol{\mathcal{C}}$} & \textcolor{datasetV}{$\boldsymbol{\mathcal{V}}$} & \textcolor{datasetC}{$\boldsymbol{\mathcal{C}}$} & \textcolor{datasetV}{$\boldsymbol{\mathcal{V}}$} & \textcolor{datasetC}{$\boldsymbol{\mathcal{C}}$} & \textcolor{datasetV}{$\boldsymbol{\mathcal{V}}$} & \textcolor{datasetC}{$\boldsymbol{\mathcal{C}}$} & \textcolor{datasetV}{$\boldsymbol{\mathcal{V}}$} \\[-1.5pt]
\midrule
\underline{\textit{Clean}} & \underline{\textit{110.47}} & \underline{\textit{122.54}} & \underline{\textit{N/A}} & \underline{\textit{N/A}} & \underline{\textit{84.68}} & \underline{\textit{105.59}} & \underline{\textit{N/A}} & \underline{\textit{N/A}} & \underline{\textit{90.53}} & \underline{\textit{122.81}} & \underline{\textit{N/A}} & \underline{\textit{N/A}} & \underline{\textit{138.40}} & \underline{\textit{134.82}} & \underline{\textit{N/A}} & \underline{\textit{N/A}} \\
DIAGNOSIS\cite{wang2024diagnosis} & 120.67 & 137.52 & 84.00 & 94.00 & 86.00 & 114.79 & 26.00 & 77.00 & 95.42 & 129.85 & 39.00 & 6.00 & 145.81 & 151.48 & 18.00 & 5.00 \\
DiffusionShield\cite{cui2025diffusionshield} & 112.01 & 121.87 & 56.80 & 56.64 & 83.81 & 103.40 & 56.94 & 56.94 & 89.99 & 119.01 & 56.88 & 56.79 & 136.97 & 142.63 & 42.00 & 45.50 \\
WatermarkDM\cite{zhao2023recipe} & 122.01 & 132.63 & 52.02 & 48.27 & 87.07 & 105.87 & 50.83 & 47.80 & 96.24 & 122.14 & 51.13 & 48.89 & 141.70 & 146.31 & 35.50 & 39.00 \\
SIREN\cite{li2025siren} & 84.00 & 122.30 & 53.12 & 51.90 & 85.14 & 105.51 & 3.32 & 6.30 & 91.74 & 119.36 & 11.19 & 12.70 & 133.85 & 139.11 & 3.50 & 2.00 \\
\midrule
Huang et al.~\cite{huang2024disentangled} & 110.47 & 122.54 & 95.81 & 96.05 & 84.68 & 105.59 & 95.37 & 96.04 & 90.53 & 122.81 & 91.97 & 91.81 & 138.40 & 134.82 & 95.81 & 94.80 \\
Rel-Zero~\cite{chen2026relzero} & 110.47 & 122.54 & 95.12 & 91.13 & 84.68 & 105.59 & 95.21 & 96.71 & 90.53 & 122.81 & 92.28 & 91.14 & 138.40 & 134.82 & 94.32 & 92.29 \\
\rowcolor{gray!10}
\textbf{Ours} & 110.47 & 122.54 & \textbf{96.15} & \textbf{96.25} & 84.68 & 105.59 & \textbf{98.36} & \textbf{98.05} & 90.53 & 122.81 & \textbf{93.65} & \textbf{92.06} & 138.40 & 134.82 & \textbf{97.42} & \textbf{96.46} \\
\bottomrule
\end{tabular}
\end{adjustbox}
\end{table*}

\subsection{Comparison Results}

The evaluation results across multiple diffusion model variants and diverse customization methods are summarized in Table~\ref{tab:compare}. As demonstrated in Table~\ref{tab:compare}, existing copyright authentication methods for traceability
of reference images in AI-generated portraits exhibit substantial limitations in generalization performance. Among existing methods, SIREN~\cite{li2025siren} achieves the highest traceability accuracy, reaching nearly 100\% for both LoRA and DreamBooth across all three diffusion model variants on VGGFace2. However, SIREN demonstrates markedly reduced traceability performance on zero-shot customization methods, such as IP-Adapter. As the other method based on statistical hypothesis testing, DIAGNOSIS~\cite{wang2024diagnosis} demonstrates effective traceability only for DreamBooth on SD-v2.1 and SDXL, and for LoRA on SD-v3.5. Compared with statistical hypothesis testing–based methods, embedding-based multi-bit watermarking approaches~\cite{cui2025diffusionshield,zhao2023recipe} exhibit poor traceability performance across all evaluated diffusion models and customization methods, primarily due to pixel misalignment caused by semantic modifications.

\begin{figure}[!t]
    \centering
    \includegraphics[width=1.0\linewidth]{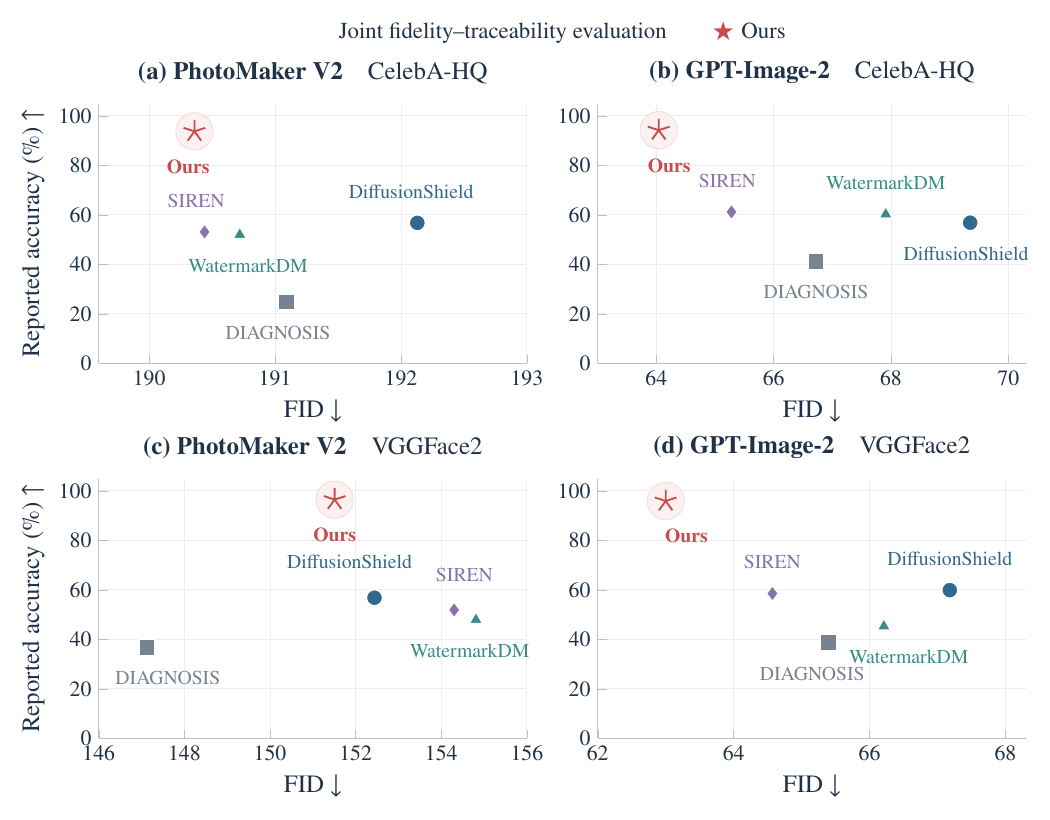}
    \caption{Generalization to unseen portrait generation methods on CelebA-HQ and VGGFace2. Each panel reports FID and recovery accuracy for one generator--dataset pair. Higher accuracy and lower FID are preferred; FID axes differ across panels.}
    \label{fig:generalization_joint}
\end{figure}

Compared with existing embedding-based methods, our approach achieves consistently high traceability performance across all evaluated scenarios, regardless of whether they employ fine-tuning or zero-shot methods. Although our accuracy is marginally lower than that of SIREN in some scenarios, our results reflect bit-wise recovery accuracy that is more reliable than the probability of hypothesis testing. Moreover, our method embeds no information into the original images, thereby ensuring lossless visual fidelity. Table~\ref{tab:compare2} further demonstrates that our method achieves significantly superior generalization performance across both white-box and black-box generation methods, outperforming existing embedding-based approaches. Figure~\ref{fig:generalization_joint} jointly visualizes FID and reported recovery accuracy for the unseen PhotoMaker V2 and GPT-Image-2 generators on CelebA-HQ and VGGFace2. Our approach extracts identity fingerprints from generated images rather than relying on detectable watermark signals, thereby ensuring robust traceability under black-box conditions.

\subsection{Robustness Evaluation}

In practice, unauthorized users may apply diverse post-processing operations to erase embedded copyright signals, thereby evading copyright authentication. Recent benchmarking work~\cite{wang2026evaluating} shows that robustness to common image distortions does not necessarily imply robustness to targeted watermark removal, motivating evaluation beyond standard post-processing. To assess the robustness of both existing methods and our approach, we process watermarked images via a diverse set of common image post-processing operations, subsequently feed the processed images into customized generation pipelines, and quantitatively evaluate the resulting traceability performance. In this experiment, we evaluate these methods on DreamBooth across three diffusion model variants. We select four common post-processing operations, including three types of digital image processing techniques—Gaussian blur, Gaussian noise, and JPEG compression—and one widely used adversarial purification method, DiffPure~\cite{nie2022diffusion}. As shown in Table~\ref{tab:distortion}, existing methods exhibit significant vulnerability to post-processing operations, whereas our approach maintains robust effectiveness across diverse distortion categories.  

\begin{table}
\renewcommand{\arraystretch}{1}
\centering
\caption{Bit accuracy and false positive under diverse Hamming distances.}
\begin{adjustbox}{max width=0.45\textwidth,center}
\begin{tabular}{c c|ccccc|c} 
\toprule
\multicolumn{2}{l|}{\multirow{2}{*}{}}                                      & \multicolumn{5}{c|}{\textbf{Test Accuracy(\%)}} & \multicolumn{1}{l}{}  \\ 
\cline{3-8}
\multicolumn{2}{l|}{}                                                       & \textbf{e=0}     & \textbf{e=1}     & \textbf{e=2}     & \textbf{e=5}     & \textbf{e=7}     & \textbf{FP(\%)}                \\ 
\hline
\multirow{5}{*}{\begin{tabular}[c]{@{}c@{}}\textbf{Error-}\\\textbf{Tolerance}\\\textbf{Threshold}\end{tabular}} & \textbf{s=0}  & 100.0 & 97.42 & 57.98 & 0.00  & 0.00   & 0.00                  \\
& \textbf{s=1}  & 100.0 & 100.0 & 99.47 & 18.02 & 0.00   & 0.00                  \\
& \textbf{s=2}  & 100.0 & 100.0 & 99.81 & 55.92 & 0.00   & 0.00                  \\
& \textbf{s=5}  & 100.0 & 100.0 & 99.61 & 95.86 & 77.38  & 0.00                  \\
& \textbf{s=7} & 100.0 & 100.0 & 100.0 & 100.0 & 100.0  & 24.00                 \\
\bottomrule
\end{tabular}
\end{adjustbox}
\centering
\label{tab:ablation}
\end{table}
\subsection{Ablation Study of Error-Tolerance Threshold}

In practical applications, the diversity and stochasticity inherent in generated images inevitably lead to bit-level mismatches between the extracted identity fingerprints and the ground-truth fingerprint corresponding to the target identity. Consequently, error tolerance must be explicitly incorporated into the design of the encryption–decryption system. However, we observe that decryption accuracy exhibits high sensitivity to the error-tolerance threshold $n$. A low threshold imposes stringent requirements on fingerprint extraction precision, whereas a high threshold relaxes the decryption constraints, thereby potentially enabling successful watermark recovery even when an identity fingerprint associated with another identity is supplied as the secret key. To systematically investigate the relationship between the error-tolerance threshold and decryption accuracy, and to identify an optimal threshold, we conduct ablation experiments across a range of error-tolerance thresholds. During encryptor and decryptor training, we vary the error-tolerance threshold $n$. For evaluation, we randomly perturb $e$ bits of the ground-truth fingerprint by replacing each with a uniformly sampled integer from the valid fingerprint value range. We measure the decryption accuracy of models trained under distinct $n$, across multiple levels of bit corruption. As shown in Table~\ref{tab:ablation}, setting the error-tolerance threshold $n$ to 5 yields consistently high decryption accuracy across all tested bit-error levels, while maintaining a zero false positive rate. Given that our fingerprint encoder achieves a 97.34\% average fingerprint extraction bit accuracy across diverse customization methods, a threshold of 5 achieves a good balance: it satisfies the required error tolerance while avoiding successful decryption using other identity fingerprints. Notably, in practical deployment, the error-tolerance threshold must be adaptively calibrated to the scale of the identity database.
\section{Conclusion}


This paper presents a non-intrusive framework for identity traceability in AI-generated portraits. Unlike embedding-based watermarking, it preserves source images; unlike style- or patch-based zero-watermarking, it combines discrete identity fingerprints with error-tolerant watermark recovery. Experiments demonstrate generalization to unseen generators and robustness under the tested distortions and purification settings. These findings highlight identity-based verification as a promising approach to portrait provenance analysis without altering image content.
\section*{LLM Usage Statement}
We used GPT-6 Astra(OpenAI) solely for grammar and formatting checks during manuscript preparation. The authors take full responsibility for the final manuscript.
{
    \small
    \bibliographystyle{ieeenat_fullname}
    \bibliography{main}
}

\clearpage
\setcounter{page}{1}
\maketitlesupplementary

\begingroup
\setcounter{equation}{0}
\renewcommand{\theequation}{S\arabic{equation}}
\renewcommand{\theHequation}{supp.\arabic{equation}}
\newcommand{\IFPh}{d_{\rm H}}

\section{Data splits}\label{sec:ifp-s1}
Figure~\ref{fig:ifp-protocol} shows how a registered reference and a generated query enter the verification protocol.
\begin{figure*}[t]
  \centering
  \includegraphics[width=.96\linewidth]{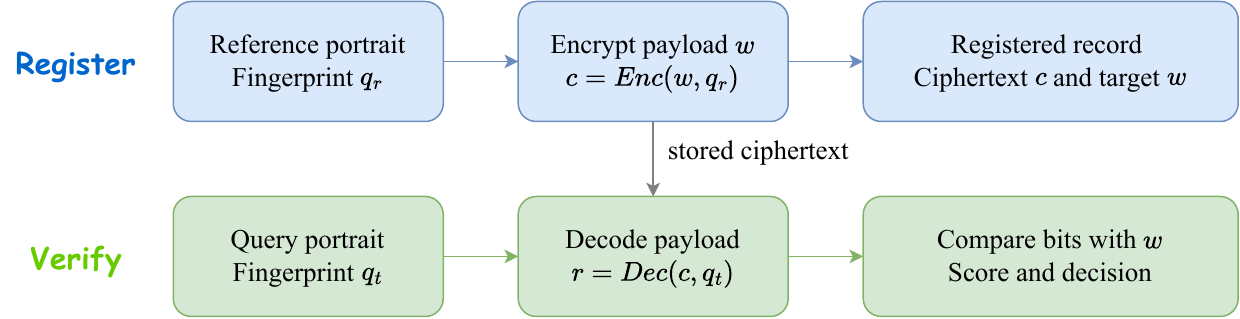}
  \caption{Registration and verification of a claimed identity. Only the registered ciphertext and the query fingerprint enter the decryptor. The reference image and the generation pipeline receive no watermark signal.}
  \label{fig:ifp-protocol}
\end{figure*}

Before face detection, each identity has four portraits in each of Sets A, B and C (Table~\ref{tab:ifp-s1}). The customization scripts use Set A. The encoder split below counts aligned images, including generated views.
\begin{table}[!t]
  \centering
  \small
  \caption{Inventory of the two source collections before face detection. The three middle columns count images.}
  \label{tab:ifp-s1}
  \begin{tabular}{lccccc}\toprule
  Collection & IDs & Set A & Set B & Set C & Total\\\midrule
  CelebA-HQ & 50 & 200 & 200 & 200 & 600\\
  VGGFace2 & 50 & 200 & 200 & 200 & 600\\\bottomrule
  \end{tabular}
\end{table}

We allocated 10901 images to the training set, 1365 to the validation set, and 1355 to the test set (Table~\ref{tab:ifp-split-counts}). These dataset splits share 101 identity keys that meet the dataset requirements. Among these, an additional "CelebA-HQ" identity key appears exclusively in the generated images. The training set split comprises 781 records from PhotoMaker and 779 records from GPT-Image-2.

\section{Portrait customization}\label{sec:ifp-s2}
Table~\ref{tab:ifp-s2} gives the defaults of the archived CelebA-HQ and VGGFace2 controllers. The SD2.1 base, SD3.5 Medium and SDXL Base 1.0 branches all default to 20 outputs at $512\times512$, 30 sampling steps and training batch size one. These counts are per launch.

The SD3.5 LoRA prompt sweep includes a studio portrait with a neutral expression, a three-quarter outdoor view and a candid portrait in side light. Its CelebA-HQ wrapper defaults to ten prompt variants, 32 steps, CFG 3.2 and LoRA scale 0.75. The SDXL IP-Adapter archive includes a general image adapter with scale 0.7 and CFG 4.5. Its images illustrate reference conditioning.

\section{Fingerprint encoder}\label{sec:ifp-s3}

\noindent\textbf{Alignment and feature extraction~}
The encoder uses a face detector and landmark predictor to align the input image. The alignment routine runs RetinaFace and keeps images with exactly one detected face. It estimates a similarity transform from the detected right eye, left eye, nose and two mouth corners to the canonical $112\times112$ crop. In this order the target coordinates (pixels) are $(38.2946,51.6963)$, $(73.5318,51.5014)$, $(56.0252,71.7366)$, $(41.5493,92.3655)$ and $(70.7299,92.2041)$. Bilinear resampling uses a zero border. Crops are read as RGB and mapped from $[0,1]$ to $[-1,1]$ channelwise. A skipped image has no extracted fingerprint. Coverage should therefore be computed before conditioning any metric on a successful crop.

\noindent\textbf{Projection head~}
The projection head applies a width-512 linear layer, batch normalization, PReLU and dropout, then a two-layer width-512 residual block. A width-128 linear layer with batch normalization, PReLU and dropout feeds a final linear layer of width 64. Dropout is disabled during inference. The residual branch applies two linear layers with batch normalization. PReLU and dropout follow the first layer, and a second PReLU follows the skip addition. The final 64 outputs feed the quantizer in main Eq. ~(6).

\begin{table}[!t]
  \centering
  \small
  \caption{Aligned images in the mixed-source encoder split. Counts include both original photographs and generated views.}
  \label{tab:ifp-split-counts}
  \begin{tabular}{lccc}\toprule
  Collection & Train & Validation & Test \\\midrule
  CelebA-HQ & 6,055 & 762 & 749 \\
  VGGFace2 & 4,846 & 603 & 606 \\\bottomrule
  \end{tabular}
\end{table}

\section{Fingerprint agreement}\label{sec:ifp-s4}
The following analysis uses a preliminary CelebA-HQ encoder trained on aligned Set A portraits and DreamBooth SD2.1 views. For two integer codes $q,q'\in\mathbb{Z}^{64}$, the Hamming distance counts unequal coordinates. Coordinate agreement and whole-code agreement follow from this count:
\begin{align}
 \IFPh(q,q') &= \sum_{j=1}^{64}\mathbf{1}\{q_j\ne q'_j\},\label{eq:ifp-hamming}\\
 A_{\rm coord}(q,q') &= 1-\IFPh(q,q')/64,\label{eq:ifp-coord}\\
 A_{\rm whole}(q,q') &= \mathbf{1}\{\IFPh(q,q')=0\}.\label{eq:ifp-whole}
\end{align}

\paragraph{Exhaustive test-pair analysis.}
We additionally read the 64 exported integer columns for each of the 811 test images. For every unordered pair of distinct rows, we compute $\IFPh$ and group by whether the two identity labels agree. This enumerates all 328,455 distinct pairs. An identity contributing more images receives more weight in this enumeration than in uniform identity sampling. Table~\ref{tab:ifp-s3} weights pairs by the sampling procedure. Exhaustive enumeration weights each unordered pair equally.
\begin{table*}[!t]
  \centering\small
  \setlength{\tabcolsep}{10pt}
  \caption{Crop is the training side length in pixels. Accum.\ counts gradient accumulation steps. Prior denotes class-image prior preservation. CFG denotes classifier-free guidance at generation. Run-specific overrides take precedence.}\label{tab:ifp-s2}
  \begin{tabular}{llccccccc}\toprule
  Method & Base & Crop & Updates & Learning rate & Rank & Accum. & Prior & CFG\\\midrule
  DreamBooth & SD2.1 & 768 & 300 & $5\times10^{-6}$ & -- & 1 & off & 7.0\\
  DreamBooth & SD3.5 & 512 & 500 & $5\times10^{-6}$ & -- & 4 & on & 4.5\\
  DreamBooth & SDXL  & 512 & 100 & $5\times10^{-6}$ & -- & 4 & on & 4.5\\
  LoRA & SD2.1 & 768 & 1,200 & $10^{-4}$ & 8 & 1 & off & 7.0\\
  LoRA & SD3.5 & 512 & 1,200 & $4\times10^{-4}$ & 8 & 1 & on & 4.5\\
  LoRA & SDXL  & 512 & 1,200 & $5\times10^{-5}$ & 4 & 1 & on & 4.5\\\bottomrule
  \end{tabular}
\end{table*}

\begin{table*}[!t]
\centering
\small
\setlength{\tabcolsep}{10pt} 
\caption{Archived pair-sampling results for the preliminary CelebA-HQ encoder. Each split contains 50 identity labels. The test set is a separate collection of generated views. These percentages measure properties of the fingerprint before watermark decoding.}\label{tab:ifp-s3}
\begin{tabular}{lcccccc}\toprule
 & & \multicolumn{2}{c}{Sampled pairs} & \multicolumn{2}{c}{Same identity (\%)} & Other identity (\%)\\
Split & Images & Same & Other & Coord.\ equal & Whole equal & Whole unequal\\\midrule
Training & 1,115 & 1,993 & 2,007 & 99.96 & 97.69 & 98.51\\
Validation & 304 & 2,020 & 1,980 & 98.23 & 93.81 & 98.18\\
New test views & 811 & 2,006 & 1,994 & 96.43 & 87.14 & 98.60\\\bottomrule
\end{tabular}
\end{table*}

\begin{figure*}[!t]
  \centering
  \includegraphics[width=.8\linewidth]{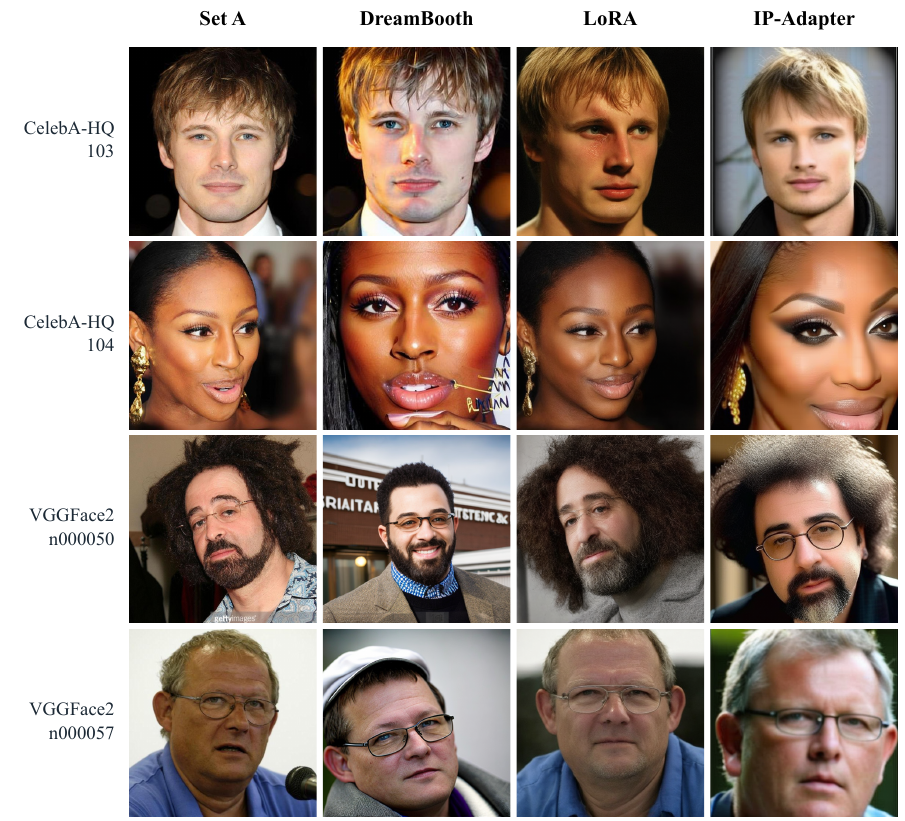}
  \caption{Portraits shown before fingerprint alignment. The columns use Set A, SD2.1 DreamBooth, SD3.5 LoRA and SDXL IP-Adapter. Within each collection we used the first two identity folders in lexicographic order common to the four columns, then the first available image by filename. The Set A image is one example from the reference set. }
  \label{fig:ifp-portraits}
\end{figure*}

\begin{figure*}[!t]
  \centering
  \includegraphics[width=.98\linewidth]{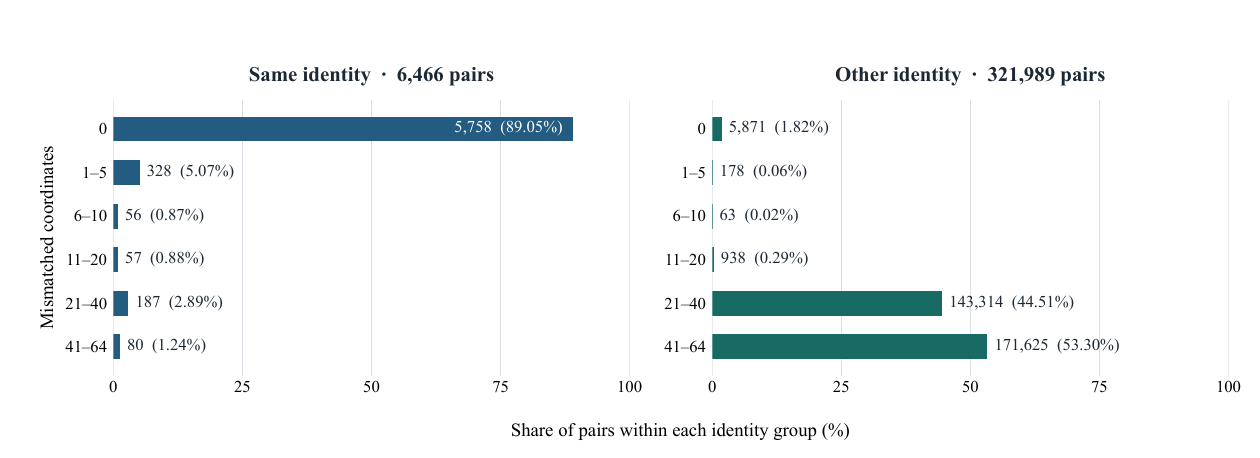}
  \caption{Fingerprint distances on all test pairs. Each bar is the share of its own identity group on a common 0--100\% scale. The exact counts retain low-frequency events.}
  \label{fig:ifp-distances}
\end{figure*}

For same-identity pairs, 6,086 of 6,466 (94.12\%) differ in at most five positions. For other-identity pairs, 6,049 of 321,989 (1.88\%) fall within the same radius. Of these other-identity pairs, 5,871 have identical codes. A deterministic decryptor supplied with the same ciphertext and identical fingerprint must return the same output, regardless of the identity label. The mean distances are 1.80 coordinates for same-identity pairs and 40.70 for other-identity pairs. These are encoder distances before decryption. 

\textbf{Consistency of Identity~}
The method first groups the test images by identity and identifies the complete integer vector that occurs most frequently within each group. This vector serves as the representative for that identity. Frequency is determined by counting exact matches across all coordinates. Selecting the vector as a whole ensures that the representative corresponds to a coordinate pattern actually observed in the test images. In this sense, it serves as a “fingerprint” of the images available for that identity.

For each identity, the script reports how often the representative occurs. It then compares the vector of each test image with the representative and reports two complementary measures of mismatch. The first is the number of coordinates at which the two vectors differ. The second is the mean absolute difference, calculated by taking the absolute difference at each coordinate and averaging these values across all coordinates. The count shows how many positions are affected, while the mean absolute difference indicates the overall magnitude of the mismatch. Two images can therefore differ from the representative at the same number of positions yet have different mean absolute differences.

Finally, the system compares the representatives of every unordered pair of distinct identities, so each pair is evaluated exactly once. Because each identity contributes one representative and is compared once with every other identity, all identities carry equal weight in this stage of the evaluation, regardless of how many test images are available for each one.

\section{Watermark codec}\label{sec:ifp-s5}

\textbf{Forward pass~}
Let $x=w\in\{0,1\}^{64}$ for the encryptor and $x=c\in(0,1)^{64}$ for the decryptor. Each instance of the module below receives the same ordered concatenation $[x;q]$. Split it into two streams and retain the correspondence between position $j$ of $x$ and position $j$ of $q$. The scale $K$ is fixed using the extrema observed on the training fingerprints.
\begin{align}
 K &= \max(1,|q_{\min}|,|q_{\max}|),\label{eq:ifp-scale}\\
 X_j &= W_x x_j+b_x+P_j,\label{eq:ifp-x-token}\\
 F_j &= W_f (q_j/K)+b_f+P_j,\label{eq:ifp-f-token}\\
 H &= \operatorname{LN}_1(X+\operatorname{MHA}_1(X,X,X)),\label{eq:ifp-self-attn}\\
 U &= \operatorname{LN}_2(H+\operatorname{MHA}_2(H,F,F)),\label{eq:ifp-cross-attn}\\[-2pt]
 o_j &= \sigma(v^\top U_j+b).\label{eq:ifp-readout}
\end{align}
Here $X,F,H,U\in\mathbb{R}^{64\times32}$ for one sample, $P$ is a learned $64\times32$ positional table and $\sigma$ is the logistic sigmoid. Each multi-head attention (MHA) uses four heads of width eight. Each layer normalization operates on the 32 features of one position. Pooling would discard the coordinate order required by the bit readout. Instantiate the block twice with independent weights, including the positional tables. Pass the encryptor's floating-point output directly to the decryptor to retain a gradient path.

\paragraph{Training settings.}
For each item, we generate a payload by sampling its bits independently from a $\mathrm{Bernoulli}(1/2)$ distribution, resampling the payload if all bits are zero. We use the same payload across all branches for that item. For each payload, we sample the replacement positions without replacement and draw a replacement value independently for each selected position.

Training uses the loss functions defined in Eqs.~(11)–(13) of the main text. The reference configuration uses $N=4$ distinct negative identities and a batch size of 32. We use the AdamW optimizer with a learning rate of $10^{-3}$, $(\beta_1,\beta_2)=(0.9,0.999)$, and a weight decay of $10^{-4}$. We set $m_2=m_3=3$, $\lambda_3=\lambda_4=1$, and $\lambda_{\mathrm{scale}}=0.1$. We compute cosine similarity with $\epsilon=10^{-8}$ for numerical stability.

\section{Verification metrics}\label{sec:ifp-s6}
In the reference reconstruction, we recover a 64-bit binary payload by thresholding each decoder output at 0.5. We exclude images for which face extraction fails from the scored set and report extraction coverage separately as the proportion of generated images for which extraction succeeds.

Let $M$ denote the number of images in the scored set, and let $w_i$ and $\hat w_i$ denote the reference and recovered payloads for image $i$, respectively. The micro-averaged bit accuracy is the fraction of correctly recovered bits across all $M$ images,
\begin{equation}
A_{\rm bit}
= \frac{1}{64M}\sum_{i=1}^{M}\sum_{j=1}^{64}
\mathbf{1}\{\hat w_{ij}=w_{ij}\}.
\label{eq:ifp-bit-accuracy}
\end{equation}
The exact-payload recovery rate is the fraction of queries for which all 64 bits are recovered correctly. Each query contributes equally to this metric,
\begin{equation}
A_{\rm exact}
= \frac{1}{M}\sum_{i=1}^{M}
\mathbf{1}\{\IFPh(\hat w_i,w_i)=0\},
\label{eq:ifp-exact-recovery}
\end{equation}
where $\IFPh(\hat w_i,w_i)$ denotes the Hamming distance between the recovered and reference payloads.

\section{Robustness}\label{sec:ifp-s8}
For the reference-image transformations described in Sec.~4.3 of the main text, the preprocessing script uses the following default settings. Gaussian blur is applied with a radius of 2 pixels using Pillow. For the noise transformation, the script adds independent Gaussian noise with a standard deviation of 10 on the 0–255 intensity scale, then clips the resulting pixel values to this range and rounds them to integers. The noise seed for each image is derived from the global seed (0 by default) and the image’s relative path.

For the JPEG transformation, the script encodes the image in memory at a quality setting of 50 with 4:2:0 chroma subsampling, then decodes it in memory. If the destination format is JPEG, the save routine performs a second JPEG encoding.

\begin{figure}[htbp]
  \centering
  \includegraphics[width=\linewidth]{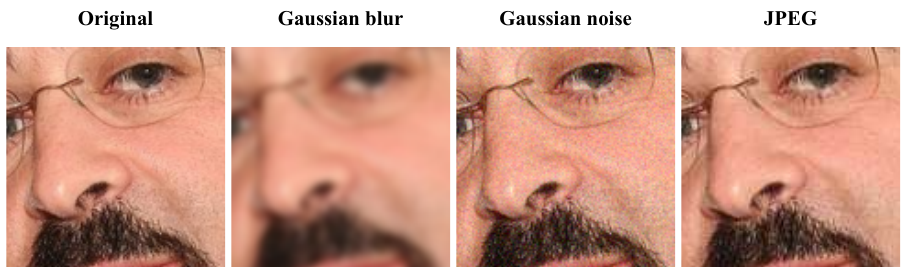}
  \caption{Central $120\times120$ patches of the same VGGFace2 Set A portrait (n000050), before and after the three digital transformations. Each operation was applied to the whole original at native resolution using the archived preprocessing routine. The four display patches are embedded losslessly.}
  \label{fig:ifp-distortions}
\end{figure}
\endgroup

\end{document}